\documentclass[
 reprint,
superscriptaddress,
 amsmath,amssymb,
 aps,
prb,
floatfix,
]{revtex4-2}

\usepackage{graphicx}
\usepackage{dcolumn}
\usepackage{bm}
\usepackage{xcolor}
\usepackage{upgreek}
\usepackage{siunitx}

\usepackage[colorlinks=true, linkcolor=blue, citecolor=blue, urlcolor=blue]{hyperref}

\begin{document}

\title{Subradiant Nanocavity Exciton-Polaritons
}

\author{Zhi Wang}
\affiliation{
 Department of Physics and Astronomy, University of Pennsylvania, Philadelphia, PA, USA
}
\author{Yiming Pang}
\affiliation{
Department of Electrical and Computer Engineering, University of California, Santa Barbara, CA, USA
}
\author{Xiang Lu}
\affiliation{
 Department of Physics and Astronomy, University of Pennsylvania, Philadelphia, PA, USA
}
\author{Jiaxun Song}
\affiliation{
 Department of Physics and Astronomy, University of Pennsylvania, Philadelphia, PA, USA
}
\author{Zhengyi Yang}
\affiliation{
 Department of Physics, Montana State University, Bozeman, MT, USA
}
\author{Lillian Thiel}
\affiliation{
Department of Electrical and Computer Engineering, University of California, Santa Barbara, CA, USA
}
\author{Xuefeng Li}
\affiliation{
Department of Electrical and Computer Engineering, University of California, Santa Barbara, CA, USA
}
\author{Kenji Watanabe}
\affiliation{
Research Center for Electronic and Optical Materials, National Institute for Materials Science, 1-1 Namiki, Tsukuba 305-0044, Japan
}
\author{Takashi Taniguchi}
\affiliation{
Research Center for Materials Nanoarchitectonics, National Institute for Materials Science,  1-1 Namiki, Tsukuba 305-0044, Japan
}
\author{Bumho Kim}
\affiliation{
 Department of Physics and Astronomy, University of Pennsylvania, Philadelphia, PA, USA
 }
\affiliation{
Department of Mechanical and Aerospace Engineering, University of Houston, Houston, TX, USA
}
\author{Galan Moody}
\affiliation{
Department of Electrical and Computer Engineering, University of California, Santa Barbara, CA, USA
}
\author{Bo Zhen}
\email{bozhen@sas.upenn.edu}
\affiliation{
 Department of Physics and Astronomy, University of Pennsylvania, Philadelphia, PA, USA
}
\author{Li He}
\email{li.he001@montana.edu}
\affiliation{
 Department of Physics, Montana State University, Bozeman, MT, USA
}

\date{\today}

\begin{abstract}
In cavity quantum electrodynamics, optical cavities concentrate light to enhance emitter--cavity coupling in the near field, while far-field radiation from the emitters often remains unchecked, limiting the lifetime of the coupled light--matter system.
Here we show that a photonic crystal nanocavity can simultaneously enhance exciton--photon coupling and suppress exciton far-field radiation in monolayer MoSe$_2$.
The nanocavity field alternates in sign on subwavelength scales and imprints this spatial profile onto a collective exciton mode.
In analogy with the Dicke model, this mode couples superradiantly to cavity photons to form exciton-polaritons, while radiation from its oppositely phased regions interferes destructively in the far field.
These subradiant exciton-polaritons exhibit a linewidth of  \qty{0.25}{\milli\electronvolt}, an order of magnitude narrower than those of state-of-the-art two-dimensional exciton-polaritons.
Together, suppressed radiative decay and subwavelength confinement enable all-optical switching of the cavity transmission at a threshold of only $\sim$\qty{100}{\atto\joule} per pulse, well below previously reported femtojoule- to picojoule-scale thresholds.
Our results demonstrate how nanophotonic cavities can unite enhanced near-field coupling with suppressed far-field radiation in two-dimensional exciton-polaritons, opening opportunities for ultralow-energy all-optical information processing and quantum nonlinear optics.
\end{abstract}

\maketitle

\begin{figure*}[!t]
    \centering
    \includegraphics[width=\textwidth]{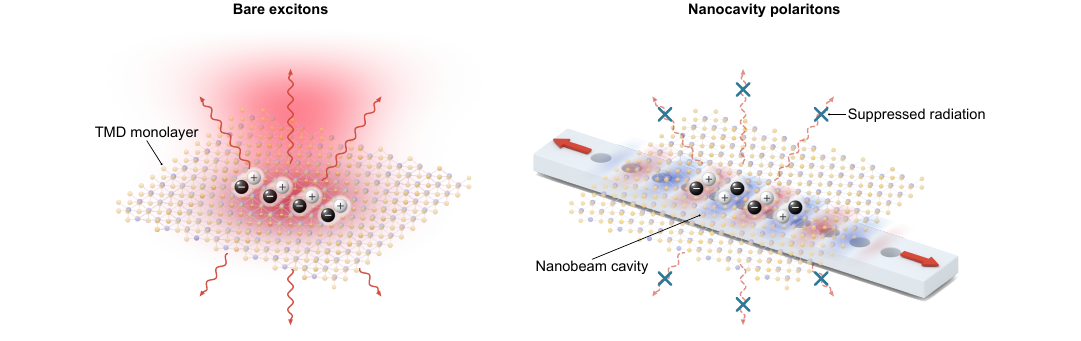}
    \caption{2D nanocavity exciton-polaritons with suppressed free-space radiation.
    Schematic comparison of bare excitons and nanocavity polaritons. Left: in a bare MoSe$_2$ monolayer, plane-wave excitation creates excitons with a uniform phase, so their emission adds constructively in the far field. Right: the structured nanocavity field (red and blue denote opposite signs) selects a collective exciton mode with an alternating phase. Its far-field emission interferes destructively (crosses), so the polaritons radiate only into the integrated waveguides (red arrows along the nanobeam).
    }
    \label{fig:device}
\end{figure*}

Excitons in two-dimensional (2D) transition metal dichalcogenides (TMDs) combine large optical oscillator strengths with pronounced Coulomb interactions, enabling strong light--matter interactions and underpinning a broad range of applications in optoelectronics and photonics~\cite{wang2018colloquium,mak2016photonics}.
When strongly coupled to cavity photons, they form exciton-polaritons that inherit their Coulomb interactions, giving rise to enhanced effective nonlinearities~\cite{tan2020interacting,emmanuele2020highly,zhang2021van,genco2025femtosecond,wang2026strongly}.
These interacting polaritons open new opportunities for studying collective phenomena such as polariton Bose--Einstein condensation~\cite{byrnes2014exciton}, and provide a foundation for technologies ranging from energy-efficient all-optical computing~\cite{sanvitto2016road} to quantum nonlinear optics~\cite{chang2014quantum, delteil2019towards,munoz2019emergence}.
Yet the same large oscillator strength that enables strong exciton--photon coupling also drives rapid exciton  radiative decay into free space~\cite{cadiz2017excitonic,zhou2020controlling}, imposing unwanted radiative loss on the resulting polaritons.
This radiative loss limits polariton lifetimes to sub-picoseconds, making it difficult to reach the densities needed for strong nonlinear responses.
The challenge is therefore to suppress exciton emission into free space while maintaining strong coupling to the cavity mode.

Here we use a photonic crystal nanocavity to suppress free-space emission from TMD exciton-polaritons through a mechanism analogous to the celebrated Dicke subradiance~\cite{dicke1954coherence,guerin2016subradiance}.
In a bare monolayer illuminated by a normally incident plane wave, the excitonic polarization is nearly uniform, and radiation from different regions adds constructively along the surface normal (Fig.~1, left).
In the nanocavity, by contrast, excitons across the monolayer couple strongly to a common optical mode.
The cavity field in turn selects a collective exciton mode whose polarization follows the spatial profile of the field: where the field reverses sign on subwavelength scales, the excitonic polarization reverses with it.
These oppositely polarized regions therefore contribute constructively to the exciton--cavity coupling, giving rise to a collective enhancement analogous to Dicke superradiance~\cite{he2023polaritonic,song2025bright}.
Meanwhile, radiation from the same regions interferes destructively in the far field, rendering the resulting exciton-polaritons subradiant (Fig.~1, right).
The prolonged lifetime allows polaritons to accumulate efficiently within the tightly confined cavity, leading to a pronounced nonlinear polariton response.
The suppression of polariton radiation has also been demonstrated through bound states in the continuum in photonic crystal slabs~\cite{dang2022realization,kravtsov2020nonlinear,ardizzone2022polariton,wu2024exciton}. However, the reported TMD polariton linewidths in these structures remain on the meV scale~\cite{kravtsov2020nonlinear}. Their large lateral mode areas also reduce the interaction energy per polariton pair.

\begin{figure*}[!htbp]
  \centering
  \includegraphics[width=\textwidth]{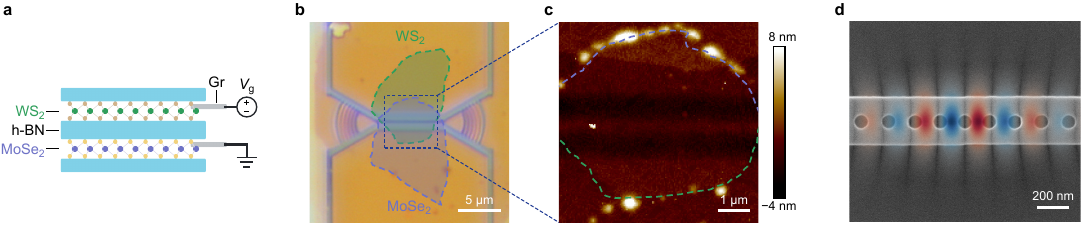}
 \caption{Device structure and nanocavity mode.
    (a)~Schematic of the heterostructure.
    (b)~Optical micrograph of the device, with the WS$_2$ and MoSe$_2$ monolayers outlined by dashed lines.
    (c)~Atomic force microscopy topography of the boxed region in (b).
    (d)~Scanning electron micrograph of the nanobeam cavity overlaid with the simulated in-plane transverse electric field.}
\label{fig:2}
\end{figure*}

We demonstrate subradiant exciton-polaritons by integrating a van der Waals (vdW) heterostructure with a high-$Q$ photonic crystal (PhC) nanobeam cavity fabricated on an InGaP-on-insulator (InGaPOI) wafer \cite{thiel2024wafer, li2026high, pang2026singly}.
The heterostructure (Fig.~2a) centers on a MoSe\(_2\) monolayer whose neutral exciton resonance couples to the nanocavity mode.
A WS\(_2\) monolayer, separated from the MoSe\(_2\) by a $\sim\SI{5}{nm}$ hexagonal boron nitride (hBN) dielectric spacer, serves as an optically transparent gate to tune the MoSe\(_2\) carrier density and excitonic response.
The high refractive index of InGaP ($n_\text{InGaP} \approx 3.38$) provides strong optical confinement, while its wide bandgap ensures negligible optical absorption near the MoSe$_2$ exciton resonance, making InGaPOI well suited for 2D exciton-polaritons.
Because the nanobeam cavity exhibits negligible free-space radiation, we couple light into and out of it through integrated waveguides, terminated with grating couplers for free-space optical access.
Prior to heterostructure transfer, the bare nanocavity exhibits a resonance at $E_\text{cav}^0 = \SI{1.665}{eV}$ at room temperature. Its linewidth (full width at half maximum, FWHM), dominated by cavity--waveguide coupling, is $\Gamma_\text{cav}^0 = \SI{0.12}{meV}$, corresponding to a loaded quality factor of $Q_\text{cav} \approx \num{1.4e4}$.
Following heterostructure transfer (Fig.~2b) and cooling to 4~K, the cavity resonance redshifts toward the MoSe$_2$ exciton resonance, and the cavity linewidth is predicted to broaden to $\Gamma_\text{cav} = \SI{0.2}{meV}$ ($Q_\text{cav} \approx \num{8e3}$) due to increased cavity--waveguide coupling (see Supplementary Information).
Atomic force microscopy (Fig.~2c) confirms a smooth topography across the active cavity region without trapped interfacial bubbles or surface residue.
This clean interface is crucial for minimizing optical scattering loss, enabling access to the intrinsic linear and nonlinear responses of the nanocavity polaritons (see Supplementary Information).

\begin{figure*}[!htbp]
    \centering
    \includegraphics[width=\textwidth]{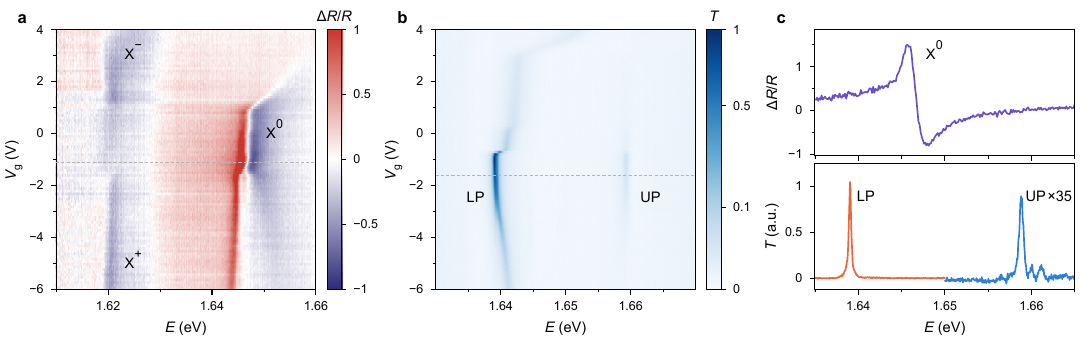}
    \caption{Linear exciton and polariton spectroscopy at 4~K. (a) Gate-dependent differential reflectance $\Delta R/R$ measured at normal incidence on the nanocavity center, showing the neutral exciton (X$^0$) and the negatively (X$^-$) and positively (X$^+$) charged trions. (b) Gate-dependent transmission $T$ through the integrated waveguides, showing the LP and UP; the color scale is nonlinear to render the weak UP visible. (c) Line cuts at the gate voltages marked by the dashed lines in (a) and (b), $V_\mathrm{g} = -1.1$~V and $V_\mathrm{g} = -1.6$~V, respectively. Top: the bare exciton resonance at $E_\mathrm{X} = 1.647$~eV. Bottom: transmission spectra of the LP and UP (UP scaled by $\times35$).}
    \label{fig:broadband}
\end{figure*}

The simulated nanocavity field exhibits an alternating spatial profile with a compact effective mode area of $A_\mathrm{eff} = \qty{0.28}{\micro\meter\squared}$ (Fig.~2d). This field selects a collective exciton mode that strongly hybridizes with the cavity photons to form exciton-polaritons.
Confinement to this compact area concentrates the resulting polaritons and enhances their mutual interactions.
In contrast, excitonic states orthogonal to the collective exciton mode remain uncoupled from the cavity and form an exciton reservoir (see Supplementary Information).

We first characterize the linear exciton and polariton responses at \qty{4}{\kelvin}. To probe the bare MoSe$_2$ exciton, we measure gate-dependent reflection spectra using white light focused at normal incidence onto the nanocavity center (Fig.~3a).
Within the charge-neutral regime ($\SI{-1.5}{V} < V_g < \SI{1.1}{V}$), the monolayer exhibits a prominent neutral exciton resonance at $E_\text{X} = \SI{1.647}{eV}$ with a linewidth of $\Gamma_\text{X} = \SI{1.8}{meV}$, consistent with strong free-space radiative broadening.
To probe the coupled system, we measure gate-dependent cavity transmission spectra through the integrated waveguides (Fig.~3b). These spectra reveal well-resolved lower-polariton (LP) and upper-polariton (UP) resonances at \(E_{\mathrm{LP}}= \qty{1.639}{\electronvolt}\) and \(E_{\mathrm{UP}} = \qty{1.659}{\electronvolt}\), corresponding to a mode splitting of $\qty{19.8}{\milli\electronvolt}$.
Fitting these energies to a coupled-oscillator model yields an exciton--photon coupling strength of $\Omega = \qty{9.6}{\milli\electronvolt}$ and a bare cavity resonance of $E_\text{cav} = \qty{1.651}{\electronvolt}$, corresponding to a blue cavity--exciton detuning of $\Delta = E_\text{cav} - E_\text{X} \approx \qty{4.7}{\milli\electronvolt}$; energy differences are evaluated from the unrounded fit values.
At this detuning, the LP is predominantly excitonic, with Hopfield coefficients \(|c_\text{X}|^2 \approx 0.62\) and \(|c_{\mathrm{cav}}|^2 \approx 0.38\).
Tuning the gate voltage outside the charge-neutral window depletes the neutral exciton oscillator strength and progressively weakens the exciton--photon coupling.
We note that the charge-neutral regions in Figs.~3a and 3b are slightly misaligned, as the doping level does not follow $V_\text{g}$ continuously and exhibits hysteresis, likely owing to the large contact resistance between the graphite electrodes and the monolayers \cite{smolenski2019interaction}.

\begin{figure*}[!htbp]
  \centering
  \includegraphics[width=\textwidth]{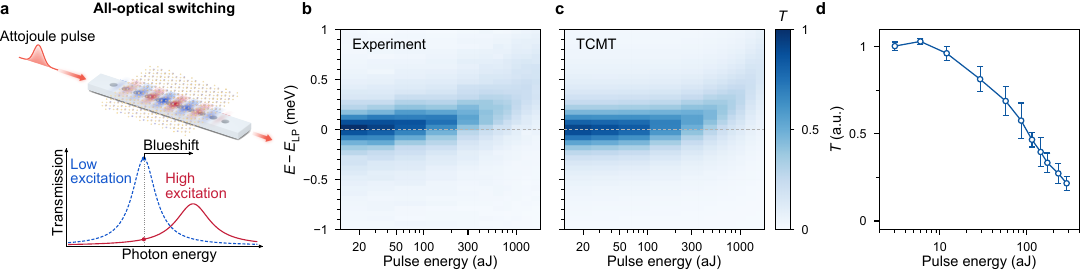}
\caption{Attojoule all-optical switching of the nanocavity polariton. (a) Schematic of the switching mechanism. An attojoule pulse blueshifts the LP resonance, switching the transmission at the low-excitation LP energy from high (blue dashed) to low (red). (b) Measured LP transmission spectra under broadband excitation as a function of pulse energy in the input waveguide. (c) Corresponding spectra calculated with the nonlinear TCMT model using the best-fit parameters. In (b) and (c), spectra are normalized to the peak transmission at the lowest pulse energy. (d) Normalized transmission at $E_\text{LP}$ under spectrally narrowed excitation as a function of pulse energy. Error bars denote the standard deviation over three independent measurements. The transmission drops to one half at $\sim\qty{100}{\atto\joule}$, which defines the switching threshold.}
  \label{fig:4}
\end{figure*}

Despite its large excitonic fraction, the LP displays an exceptionally narrow linewidth of $\Gamma_\text{LP}=\mathrm{0.25}$ meV (Fig.~3c) -- an order of magnitude narrower than those of state-of-the-art 2D exciton-polaritons~\cite{wang2026strongly,li2024van}. It also lies far below the value predicted by the simplified coupled-oscillator model as a fraction-weighted average of the bare exciton and cavity linewidths, $\Gamma_{\mathrm{LP}}^{\mathrm{com}} = \qty{1.2}{\milli\electronvolt}$.
This linewidth narrowing confirms a strong suppression of free-space radiation from the collective exciton mode upon hybridization with the nanocavity field, leaving nonradiative exciton dephasing ($\Gamma^{*}$) and bare cavity decay ($|c_\text{cav}|^2 \Gamma_\text{cav}$) as the primary polariton decay channels.
By contrast, the UP exhibits a broader linewidth of \(\Gamma_{\mathrm{UP}} = \qty{0.44}{\milli\electronvolt}\) and a lower peak transmission, consistent with increased dephasing of higher-energy polariton states \cite{tan2020interacting,wang2026strongly}.

Combining the prolonged polariton lifetime with subwavelength mode confinement substantially enhances the nonlinear polariton response at low excitation energies.
To probe this nonlinearity, we excite the device with femtosecond laser pulses centered on the LP resonance (pulse bandwidth $\sim \qty{4.8}{\milli\electronvolt}$) and record the transmitted spectrum as a function of pulse energy in the input waveguide (Fig.~4a).
We vary the pulse energy by adjusting the laser repetition rate while keeping the average optical power fixed at $\qty{50}{\femto\watt}$ to avoid optical doping.
As shown in Fig.~4b, increasing the pulse energy induces a pronounced LP blueshift, accompanied by spectral broadening and reduced transmission. Control measurements rule out optical doping and the intrinsic nonlinearity of the InGaP nanocavity as explanations for the observed nonlinear response (see Supplementary Information).
We attribute this nonlinear response to exciton--exciton interactions, acting on the polaritons through their collective excitonic component.
Specifically, as the pulse energy increases, the growing polariton population leads to an LP blueshift through interactions within the collective exciton mode and between this mode and the incoherent exciton reservoir.
Furthermore, the corresponding scattering rate from the collective mode into the reservoir also increases with density, leading to excitation-induced dephasing (EID) \cite{moody2015intrinsic,takemura2015dephasing,takemura2016coherent} and thereby broadening the LP resonance.

To connect these microscopic processes quantitatively to the observed nonlinear response, we develop a nonlinear temporal coupled-mode theory (TCMT) describing the interacting polariton--reservoir dynamics.
Because the excitation pulse duration is much shorter than the LP lifetime ($\hbar /\Gamma_{\mathrm{LP}}\approx \qty{2.6}{\pico\second}$), the polariton population continues to evolve after the pulse passes, and the measured transmission spectrum integrates this transient evolution according to (see Supplementary Information):
\begin{equation}
\label{eq:polariton_model}
\begin{aligned}
\frac{d\psi}{dt}
&= -\frac{i}{\hbar}
\left(E_{\mathrm{LP}} + U_B|\psi|^2 + U_R N_R\right)\psi \\
&\quad -\frac{1}{2\hbar}
\left(\Gamma_{\mathrm{LP}} + V_B|\psi|^2 + V_R N_R\right)\psi \\
&\quad + c_{\mathrm{cav}}
\sqrt{\frac{\Gamma_{\mathrm{cav}}}{2\hbar}}s_{\mathrm{in}}, \\[6pt]
\frac{dN_R}{dt}
&= -\frac{1}{\hbar}\Gamma_R N_R
+ \frac{1}{\hbar}\Gamma^*|c_{\mathrm{X}}|^2|\psi|^2 \\
&\quad + \frac{1}{\hbar}
\left(V_B|\psi|^2 + V_R N_R\right)|\psi|^2, \\[6pt]
s_{\mathrm{out}}
&= c_{\mathrm{cav}}
\sqrt{\frac{\Gamma_{\mathrm{cav}}}{2\hbar}}\psi.
\end{aligned}
\end{equation}
Here, $\psi$ is the LP amplitude (with $|\psi|^2$ representing the LP number), $N_R$ is the incoherent reservoir exciton population, and $|s_{\mathrm{in}}|^2$ and $|s_{\mathrm{out}}|^2$ denote the input and transmitted photon fluxes, respectively.
In the linear regime, the LP has energy $E_\text{LP}$ and linewidth $\Gamma_\text{LP}$, and is driven through the input waveguide with coupling amplitude $c_{\mathrm{cav}}\sqrt{\Gamma_\text{cav}/2\hbar}$.
Interactions among collective excitons and with the exciton reservoir blueshift the LP energy by $U_B$ per polariton and $U_R$ per reservoir exciton, while increasing its decay by $V_B$ per polariton and $V_R$ per reservoir exciton.
The reservoir, in turn, is populated via pure exciton dephasing ($\Gamma^{*} |c_X|^2 |\psi|^2 / \hbar$), and excitation-induced dephasing ($(V_B |\psi|^2 + V_R N_R)  |\psi|^2 / \hbar$), and decays at rate $\Gamma_R / \hbar$.
Using the linear parameters extracted from Fig.~3, we fit the pulse-energy-dependent transmission spectra in Fig.~4b with the nonlinear TCMT model.
The simulated spectra obtained from $|s_\text{out}(t)|^2$ reproduce the experimental measurement (Fig.~4c), yielding interaction coefficients $U_B = (1.86 \pm 0.08)\,\unit{\micro\electronvolt}$ and $U_R = (2.23 \pm 0.43)\,\unit{\micro\electronvolt}$, as well as EID coefficients $V_B = (1.30 \pm 0.15)\,\unit{\micro\electronvolt}$ and $V_R = (2.10 \pm 0.28)\,\unit{\micro\electronvolt}$.
After accounting for the excitonic Hopfield fraction and the effective mode area $A_\text{eff}$, the inferred exciton--exciton interaction and dephasing strengths are comparable in scale to values reported for monolayer TMDs \cite{emmanuele2020highly,tan2020interacting,zhang2021van}.

To determine the minimum pulse energy required for all-optical switching of the cavity transmission, we measure the pulse-energy-dependent transmission with the excitation laser bandwidth narrowed to $\sim \qty{0.67}{\milli\electronvolt}$ -- approximately three times the LP linewidth -- to improve spectral overlap with the resonance.
Figure~4d shows the transmission at the low-excitation LP energy as a function of pulse energy.
We define the switching threshold as the pulse energy at which this transmission drops to half of its low-excitation value.
This threshold is reached at a pulse energy of only $\sim\qty{100}{\atto\joule}$.
The model gives a peak intracavity population of $N_{\mathrm{th}}\approx$~40 polaritons at this threshold.
The measured switching energy is well below the femtojoule- and picojoule-scale thresholds previously reported in 2D exciton-polariton platforms \cite{wang2026strongly,genco2025femtosecond}, highlighting the combined benefit of the prolonged polariton lifetime and subwavelength mode confinement.

In summary, our results demonstrate how nanophotonic cavities can unite enhanced collective exciton--photon coupling with suppressed radiative loss in 2D exciton-polariton systems.
Applying this joint control of coupling and dissipation to other nanophotonic systems, including photonic crystal slabs, could sustain the long-lived polariton populations needed to explore collective phenomena such as polariton lasing and polariton Bose--Einstein condensation.
Moreover, subradiance and nanoscale confinement bring the model-inferred all-optical switching population within two orders of magnitude of the single-polariton level.
The remaining gap could be narrowed by strongly coupling cavity photons to moir\'{e} excitons or trions, whose nonlinear responses can be substantially stronger than those of neutral excitons~\cite{zhang2021van,tan2020interacting,emmanuele2020highly}.
Combining these enhanced nonlinear interactions with narrow polariton linewidths and nanoscale confinement could bring single-polariton nonlinearities within experimental reach.

\section*{Author Contributions}
\noindent L.H. and B.Z. conceived the project. Z.W. fabricated the heterostructure devices with assistance from X. Lu and Z.Y. Y.P., L.T., X. Li, and G.M. fabricated the bonded InGaPOI wafers and photonic devices. Z.W. and L.H. performed the measurements. B.K. provided the MoSe$_2$ crystals. T.T. and K.W. provided hBN crystals. All authors discussed the results and contributed to writing the manuscript. L.H. and B.Z. supervised the project. \\

\begin{acknowledgments}
\noindent We thank James Hone for providing the high-quality MoSe$_2$ crystals used in this work. L.H. acknowledges support from the NSF through the EPSCoR Research Fellows program under Award No. 2624576 and the MonArk NSF Quantum Foundry (Q-AMASE-i program) under Award No. DMR-1906383. The work at UCSB was supported by the Defense Advanced Research Projects Agency (INSPIRED program award No. D24AC00166-00) and the NSF (Quantum Foundry Grant No. DMR-1906325). L.T. acknowledges support from the NSF Graduate Research Fellowship Program.
Z.W., X. Lu, J.S., and B.Z. acknowledge support from the U.S. Army Research Office through the SANDMAN MURI (Grant No. W911NF-24-1-0224) and from the National Science Foundation and the Air Force Research Laboratory through REFLEQTS (NSF Award No. 2529072).
K.W. and T.T. acknowledge support from the CREST (JPMJCR24A5), JST and World Premier International Research Center Initiative (WPI), MEXT, Japan.
\end{acknowledgments}

\bibliography{apssamp}

\end{document}